\documentclass[10pt,twocolumn,letterpaper]{article}

\usepackage{preprint}
\usepackage{graphicx}
\usepackage{cuted}
\usepackage{stfloats}
\usepackage{caption}
\usepackage{booktabs,multirow}
\usepackage{float}
\newcommand{\shortname}{TopoRefine\xspace}

\definecolor{linkblue}{rgb}{0.21,0.49,0.74}
\usepackage[pagebackref,breaklinks,colorlinks,allcolors=linkblue]{hyperref}

\title{TopoRefine: Geometry-Guided Topology Refinement for Native 3D Generation}

\author{
Dongfang Sun$^{1,2,*}$ \quad
Xianze Fang$^{2,*}$ \quad
Jingnan Gao$^{1,*,\dagger}$ \quad
Qiyuan Feng$^{3,2}$ \quad
Jiayin Zhu$^{4,2}$ \\[2pt]
Yunuo Chen$^{1}$ \quad
Jiangjing Lyu$^{2,\dagger}$ \quad
Yichao Yan$^{1,\ddagger}$ \\[6pt]
$^{1}$Shanghai Jiao Tong University \quad
$^{2}$Alibaba Group \\[2pt]
$^{3}$Tsinghua University \quad
$^{4}$National University of Singapore \\
\href{https://seven7sun.github.io/TopoRefine/}
{\texttt{https://seven7sun.github.io/TopoRefine/}} \\
}

\begin{document}

\twocolumn[{%
\renewcommand\twocolumn[1][]{#1}%
\maketitle
\captionsetup{type=figure}
\begin{center}
\vspace{-30pt}
\includegraphics[width=\textwidth]{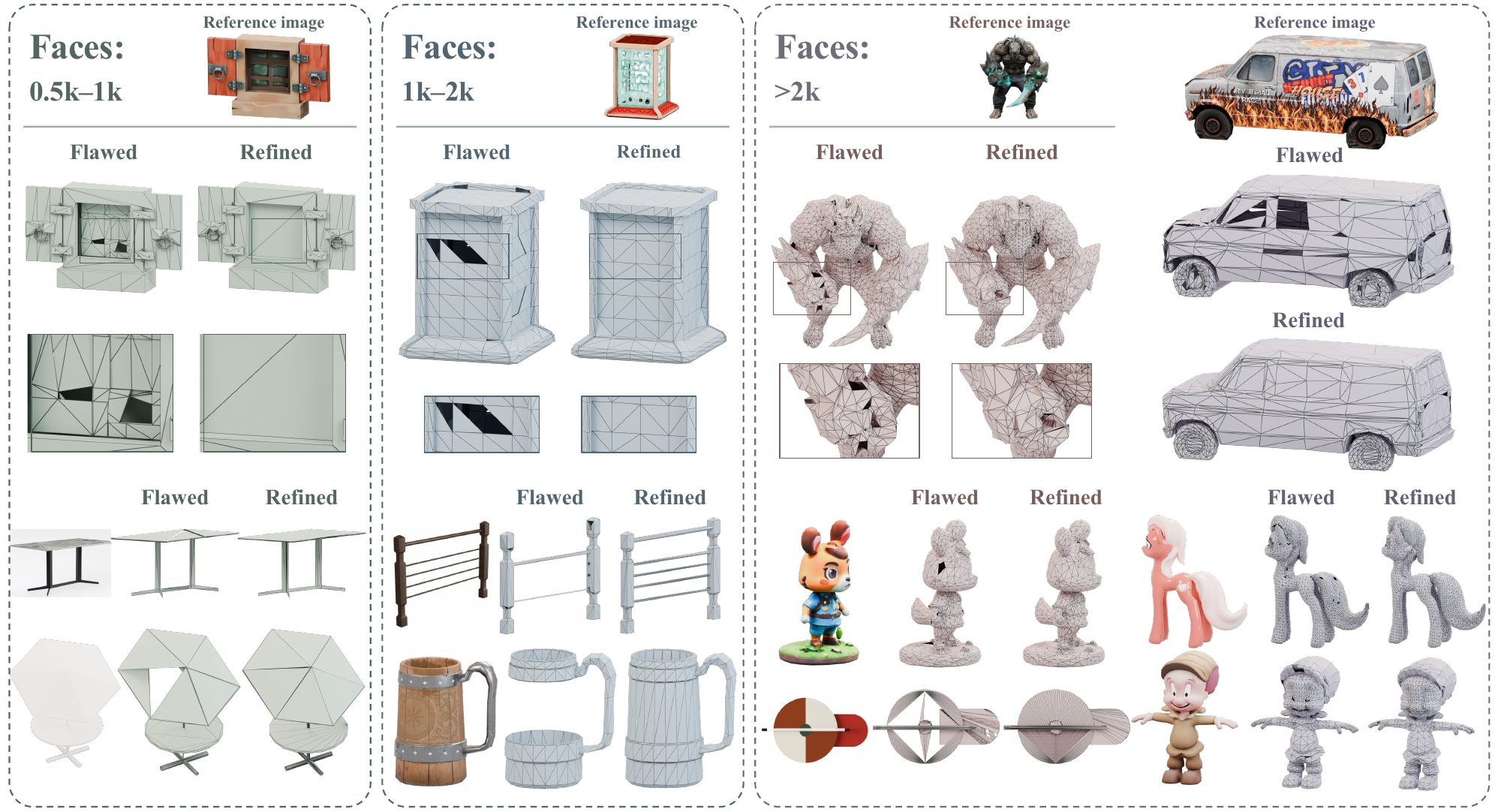}
\caption{\textbf{Geometry-guided topology refinement with \shortname.} By correcting vertex placement and allocation before reconstructing connectivity, \shortname recovers missing surfaces and improves the structure of generated native meshes. Examples are grouped by reference mesh face counts. \textit{Flawed} and \textit{Refined} denote the original generated meshes and the outputs of \shortname, respectively. Reference images depict the corresponding assets, while close-ups highlight local corrections. \textit{Best viewed with zoom-in.}}
\label{fig:teaser}
\end{center}
}]
\begingroup
\renewcommand{\thefootnote}{}
\footnotetext{%
$^{*}$Equal contribution. \quad
$^{\dagger}$Project leaders. \quad
$^{\ddagger}$Corresponding author.
}
\endgroup

\begin{abstract}
Recent advances in 3D generation have enabled the direct mesh generation with explicit vertices and faces, but their outputs may still lack fine details or contain unintended surface gaps.
These defects can stem from misplaced or insufficient local vertices and may persist despite connectivity changes.
We introduce \shortname, a geometry-guided mesh refinement framework that addresses these errors by jointly refining vertex positions and local vertex counts before reconstructing connectivity.
Specifically, we encode the input vertices into a shared latent shape representation, from which local vertex allocation is predicted to guide coordinate reconstruction.
This couples the number and placement of reconstructed vertices within a common geometric context, keeping local corrections consistent with the overall shape.
A vertex-to-face module then reconstructs mesh faces from the refined vertices, incorporating these geometric corrections into the final mesh.
Extensive experiments demonstrate state-of-the-art mesh refinement performance, improving geometric accuracy and connectivity quality on outputs from leading mesh generators.
\end{abstract}

\section{Introduction}
\label{sec:intro}

3D meshes are a fundamental representation for animation, geometric editing, and physical simulation~\cite{chen2024meshanything,hao2024meshtron}.
Their suitability for downstream use depends on both geometric fidelity and mesh structure, as vertex distribution and face connectivity affect editing and deformation~\cite{botsch2004remeshing}.
Consequently, poorly organized structures can increase processing costs and require substantial manual cleanup.
Although recent 3D generation methods have made substantial progress using neural fields~\cite{poole2022dreamfusion,gao2022get3d,lin2023magic3d,jun2023shap,wang2023prolificdreamer} and learned shape representations~\cite{zeng2022lion,cheng2023sdfusion,zhang20233dshape2vecset,zhao2023michelangelo,hong2023lrm,ren2024xcube,zhang2024clay,xiang2025structured,li2025triposg}, these advances in shape synthesis do not by themselves ensure that the extracted meshes meet these structural requirements.
Generating 3D meshes with well-structured topology is therefore crucial for producing high-quality assets with both accurate geometry and coherent surface structure.

Toward this goal, native mesh generation requires modeling both discrete connectivity and vertex geometry while accommodating variable numbers of vertices and faces.
Autoregressive approaches~\cite{nash2020polygen,siddiqui2024meshgpt,chen2024meshanything,chen2024meshxl,lin2026meshripple} serialize meshes into token sequences, but sequential decoding becomes increasingly costly as mesh complexity grows.
Continuous latent approaches~\cite{zhao2026lato,li2026meshflow} address this bottleneck by encoding geometry and connectivity into representations that flow models can generate in parallel.
Recent factorized models~\cite{lato2,wang2026nexus,fang2026taoflowforge,kim2025fastmesh} separate vertex generation from connectivity prediction, constructing faces from an explicit set of generated vertices.
In these methods, connectivity reconstruction depends on the quality of the generated vertex set.

\begin{figure}[t]
    \centering
    \includegraphics[width=\columnwidth]{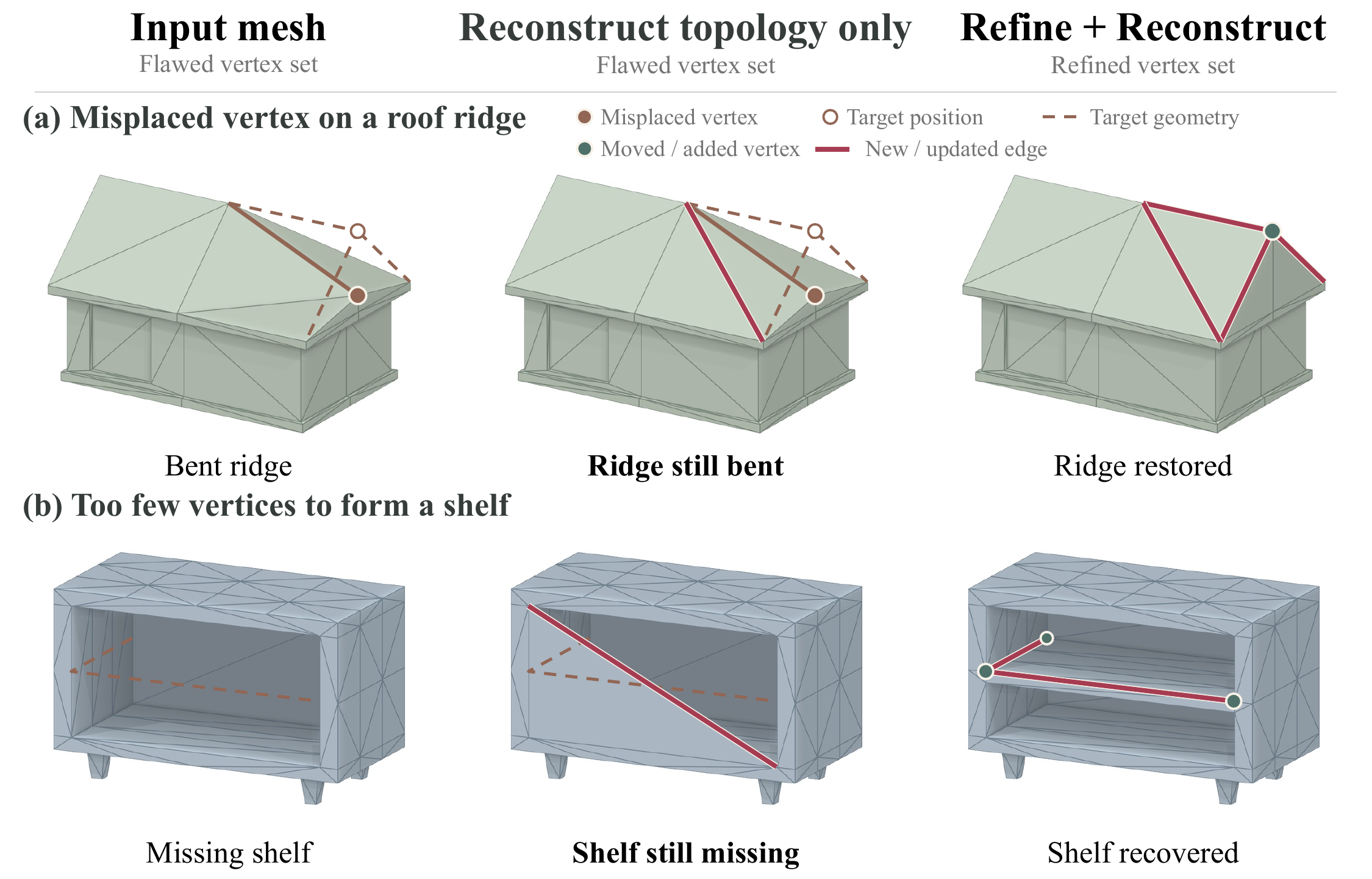}
    \caption{\textbf{How the vertex set constrains the reconstructed surface.}
    Faces are reconstructed from the flawed vertices (middle) or the refined vertices (right).
    \textbf{(a)} Moving one vertex straightens the roof ridge.
    \textbf{(b)} Adding vertices reconstructs the missing shelf.}
    \label{fig:vertex_refinement_motivation}
\end{figure}

Our key observation is that the geometry of the reconstructed surface depends on both where vertices are placed and how many vertices are available in each local region.
Generated meshes may omit fine structures or contain unintended surface gap and such defects can originate from the vertex set.
As shown in Fig.~\ref{fig:vertex_refinement_motivation}, a misplaced vertex can distort multiple incident faces, while insufficient vertices in a region limit the detail those faces can represent.
In such cases, changing connectivity alone leaves the underlying geometric errors unresolved.
Just as PyMeshLab's Close Holes filter~\cite{pymeshlab} can be applied to an existing mesh to patch a surface gap, these geometric errors motivate a repair step that operates directly on a mesh after generation.
Extending this role to vertex-level correction would allow geometric errors in the outputs of different generators to be addressed through a common repair procedure.

To this end, we introduce TopoRefine, a geometry-guided framework that learns to refine the vertex set of a generated mesh before reconstructing its faces.
Whereas MeshRepair~\cite{wang2026meshrepair} organizes repair around face edits while preserving existing vertex coordinates, \shortname{} jointly refines vertex positions and local allocation, allowing geometric errors shared by multiple faces to be addressed at the vertex level before connectivity is reconstructed.
To keep these local corrections consistent with the overall shape, the input vertices are encoded into a shared latent shape representation.
Local vertex allocation predicted from this representation guides coordinate decoding, coupling the number and placement of reconstructed vertices within the same geometric context.
A vertex-to-face model then reconstructs mesh faces from the refined vertex set.

Extensive experiments show that \shortname improves both geometric accuracy and connectivity quality over the unrefined outputs.
Ablation studies further demonstrate correcting vertex positions improves connectivity reconstruction, with further gains from adjusting vertex allocation. Together, these findings provide empirical support for conditioning connectivity reconstruction on an explicitly refined vertex set.
In summary, our contributions are threefold:
\begin{itemize}
    \item We introduce \shortname, a \textbf{geometry-guided mesh refinement framework} that conditions connectivity reconstruction on an explicitly refined vertex set.
    \item We develop a vertex correction module that \textbf{jointly refines local vertex counts and positions}, and integrate it with a vertex-to-face module that reconstructs mesh connectivity from the refined vertex set.
    \item We demonstrate that \shortname achieves \textbf{state-of-the-art mesh refinement performance}, improving geometric accuracy and connectivity quality on outputs from leading generators, with \textbf{robust generalization to unseen generator outputs}.
\end{itemize}

\section{Related Work}
\label{sec:formatting}

\noindent\textbf{Native mesh generation.}
Native mesh generators explicitly model vertex geometry and connectivity through different representations~\cite{nash2020polygen,alliegro2023polydiff,shen2024spacemesh,kim2025fastmesh}. Autoregressive approaches~\cite{nash2020polygen,siddiqui2024meshgpt,chen2024meshanything,chen2024meshxl,wang2026face} predict sequences of coordinates, vertex indices, or learned mesh tokens. Methods based on adjacency-aware traversal~\cite{lin2026meshripple}, tree sequencing, and patch-based compression~\cite{chen2025meshanythingv2,tang2024edgerunner,lionar2025treemeshgpt,weng2025bpt} reduce sequence redundancy, while Meshtron~\cite{hao2024meshtron} and DeepMesh~\cite{zhao2025deepmesh} explore architectural scaling and preference alignment, respectively. Diffusion and flow-based methods~\cite{peebles2023scalable,lipman2023flow,liu2023flow}, including PolyDiff~\cite{alliegro2023polydiff} and MeshCraft~\cite{he2025meshcraft}, model mesh distributions through quantized triangle soups or continuous face-level representations. Continuous connectivity representations~\cite{shen2024spacemesh} and mesh latent spaces~\cite{zhao2026lato,li2026meshflow} provide further alternatives for decoding discrete mesh structure. Recent factorized approaches like LATO.2, Nexus and Taoflowforge~\cite{lato2,wang2026nexus,fang2026taoflowforge} separate vertex generation from topology prediction conditioned on the resulting geometry. Our work addresses the correction of existing generation outputs, learning to revise vertex positions and local counts before reconstructing connectivity.

\noindent\textbf{Point cloud denoising and mesh repair.}
Our vertex correction task is related to point cloud denoising.
Existing denoising methods~\cite{rakotosaona2020pointcleannet,luo2021scoredenoise,edirimuni2023iterativepfn} recover clean surface samples through outlier removal, displacement prediction~\cite{zhang2021pointfilter}, or iterative updates.
Upsampling methods~\cite{yu2018punet,he2023gradpu,li2019pugan,qian2021pugcn} additionally increase sampling density.
However, the distinction lies in what the points represent.
Conventional denoising primarily treats points as samples of an underlying surface~\cite{hermosilla2019total} while our inputs are mesh vertices.
Moving these vertices onto the surface does not necessarily recover their intended configuration, since tangential displacement and incorrect local counts can leave surface proximity largely unchanged while altering the mesh structure they support.
Our supervision therefore targets mesh vertex positions and allocation.
PDT~\cite{wang2025pdt} similarly emphasizes the target point distribution by transforming point sets into structured outputs such as keypoints, joints, and feature lines.
Complementary geometric repair methods~\cite{attene2010meshfix,huang2020manifoldplus,liepa2003filling,nooruddin2003repair} address surface validity through local repair or manifold reconstruction.
MeshFix~\cite{attene2010meshfix} removes defective regions and patches the resulting gaps to obtain a single watertight mesh.
The Close Holes filter in PyMeshLab~\cite{pymeshlab} fills boundary loops up to a specified size, measured by the number of edges along each loop. 
Learned approaches extend these capabilities: SpaceMesh~\cite{shen2024spacemesh} supports connectivity repair, and MeshPad~\cite{li2025meshpad} enables sketch-conditioned mesh editing.
MeshRepair~\cite{wang2026meshrepair} deletes and adds faces, preserving unedited faces and introducing vertices when needed, but does not reposition existing vertices.
In contrast, \shortname jointly refines vertex positions and local counts before reconstructing connectivity from the refined vertices.
\section{Method}
\label{sec:method}
\begin{figure*}[t]
    \centering
    \includegraphics[width=\textwidth]{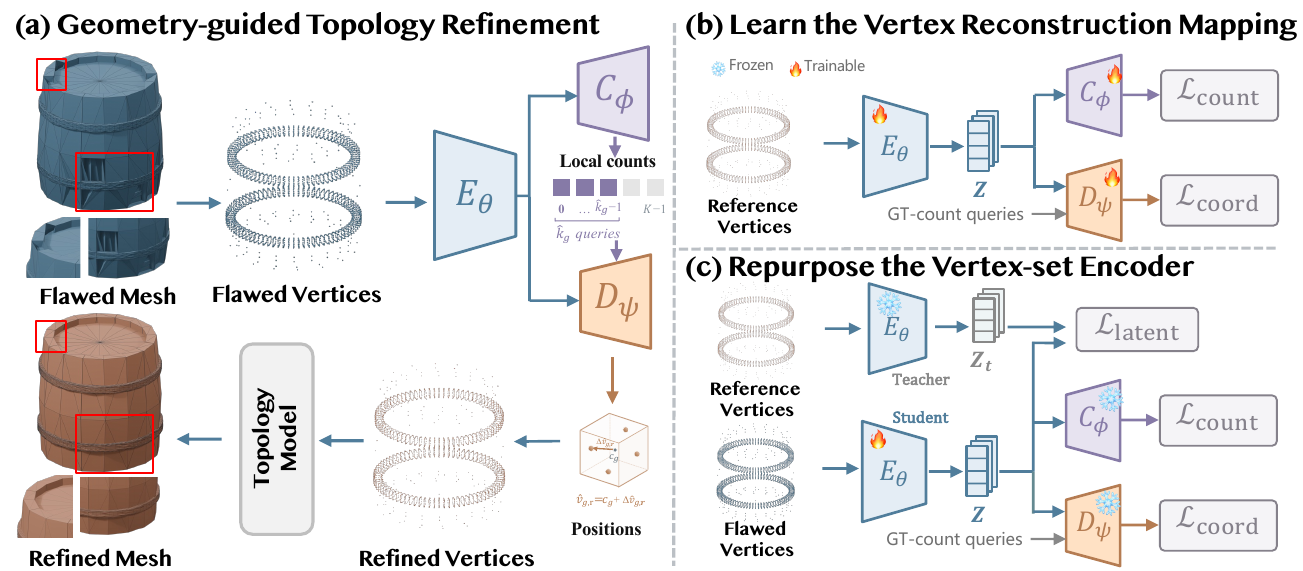}
    \caption{\textbf{Overview of TopoRefine.} \textbf{(a)} The encoder $E_\theta$ extracts shape features from flawed vertices. The decoder $C_\phi$ predicts local vertex counts, and $D_\psi$ decodes positions with one query per output vertex. The topology model connects the refined vertices to form mesh faces. \textbf{(b)} We jointly train the encoder and decoders to reconstruct reference vertices, using GT counts for coordinate queries. \textbf{(c)} We adapt the encoder to flawed inputs, supervised by a frozen teacher encoding reference vertices and reconstruction losses through the frozen decoders.}
    \label{fig:pipeline}
\end{figure*}
\subsection{Problem Formulation and Overview}
\label{sec}

Given the vertex set $\widetilde{\mathcal{V}}$ of a generated mesh, \shortname reconstructs a refined mesh $\widehat{\mathcal{M}}=(\widehat{\mathcal{V}},\widehat{\mathcal{F}})$. Our formulation follows from the observation that a misplaced vertex affects several incident faces, while insufficient local vertices limit the detail those faces can represent. We therefore first correct vertex positions and local counts, addressing the underlying vertex errors. Since these corrections can alter both geometry and vertex-set size, we subsequently reconstruct connectivity over the revised vertex set:
\begin{equation}
\begin{aligned}
    \widehat{\mathcal{M}}
    &= \left(
        \widehat{\mathcal{V}},
        \widehat{\mathcal{F}}
    \right) \\
    &= \left(
        \mathcal{R}(\widetilde{\mathcal{V}}),
        (\mathcal{T}\circ\mathcal{R})
        (\widetilde{\mathcal{V}})
    \right).
\end{aligned}
\label{eq:refinement_pipeline}
\end{equation}

Here, the vertex correction mapping $\mathcal{R}$ predicts local counts and vertex positions from a shared latent shape representation. The counts determine how many vertices to reconstruct per region, coupling local allocation with coordinate recovery. The refined vertices then condition the topology model $\mathcal{T}$ to reconstruct $\widehat{\mathcal{F}}$.

\subsection{Geometry-guided Topology Refinement via Vertex Correction}
\label{sec:vertex_reconstruction}

\noindent\textbf{Hierarchical Vertex Representation.}
We use two spatial scales to provide coordinate reconstruction and local count prediction with a shared geometric representation. At the fine scale, input and reference vertices are quantized onto a fine grid in the shared frame $[-1,1]^3$. For a vertex set $\mathcal{V}$, the fine-scale representation is
\begin{equation}
    \mathcal{Q}_f(\mathcal{V})
    =
    \left\{
        \mathbf{c}_f\!\left(\pi_f(\mathbf{v})\right)
        :
        \mathbf{v}\in\mathcal{V}
    \right\},
    \label{eq:fine_vertex_representation}
\end{equation}
where $\pi_f$ maps vertices to fine cells and $\mathbf{c}_f$ returns their centers. Each occupied fine cell contributes one representative. We denote the quantized reference set by $\mathcal{V}^{*}$. At the coarse scale, we group fine cells into coarse regions to define the domains for count prediction. The input-occupied coarse cells form the candidate set $\mathcal{G}(\widetilde{\mathcal{V}})$, with target counts
\begin{equation}
    k_g^{*}
    =
    \left|
    \left\{
        \mathbf{v}\in\mathcal{V}^{*}
        :
        \pi_c(\mathbf{v})=g
    \right\}
    \right|,
    \label{eq:local_count_target}
\end{equation}
where $\pi_c$ maps vertices to coarse cells and $g\in\mathcal{G}(\widetilde{\mathcal{V}})$. More generally, targets can exceed or fall below input counts, including zero for cells without reference vertices,  providing supervision for local vertex addition and removal.

\noindent\textbf{Global Shape Context for Vertex-set Refinement.}
Although the preceding representation defines targets per coarse cell, the vertices observed within a single cell provide only a partial and potentially corrupted description of the shape.
To guide local corrections with global context, we encode the input vertex set into shared latent tokens:
\begin{equation}
    \mathbf{Z}
    =
    E_{\theta}(\widetilde{\mathcal{V}})
    \in \mathbb{R}^{L\times d},
    \label{eq:shared_shape_encoding}
\end{equation}
where $L$ and $d$ are the token count and dimension. The encoder first projects Fourier-encoded coordinates into vertex features, which learned latent queries aggregate through cross-attention~\cite{zhang20233dshape2vecset}. Interleaved self-attention then integrates information across tokens. Both decoders access this fixed-size representation of the variable-size input, inferring local counts and positions from a common shape context.

\noindent\textbf{Local Vertex Allocation through Prefix Selection.}
In the count decoder $C_\phi$, a query initialized from each candidate cell center $\mathbf{c}_g$ attends to $\mathbf{Z}$ through the count decoder:
\begin{equation}
    \boldsymbol{\ell}_g
    =
    C_{\phi}(\mathbf{Z},\mathbf{c}_g)
    \in \mathbb{R}^{K},
    \label{eq:local_count_logits}
\end{equation}
where $K$ is the maximum number of vertex slots per cell. Each channel predicts the existence of an ordered slot, whose position is decoded subsequently. A count $k$ activates the first $k$ slots and deactivates the rest, expressing allocation as prefix selection.
To obtain a valid allocation, we evaluate all prefix lengths, including the empty prefix:
\begin{equation}
\begin{aligned}
    s_g(0) &= 0,
    \qquad
    s_g(k) = \sum_{r=0}^{k-1}\ell_{g,r}, \\
    \widehat{k}_g
    &=
    \underset{k\in\{0,\ldots,K\}}{\arg\max}
    \;s_g(k).
\end{aligned}
\label{eq:prefix_decode}
\end{equation}
Under a Bernoulli model of slot existence, $s_g(k)$ is the prefix log-probability up to a term shared by all lengths. Prefix selection ensures contiguous active slots without requiring monotonic logits. The selected count $\widehat{k}_g$ determines the number of coordinate queries, with zero producing none.

\noindent\textbf{Vertex Reconstruction.}
With the local counts determined, we next reconstruct the allocated vertices. Since a region center alone cannot distinguish multiple coordinate queries, we assign zero-based local ranks $r=0,\ldots,\widehat{k}_g-1$. Fixed sinusoidal frequencies encode absolute ranks independently of the local count, which is supplied through a separate channel. For each region with $\widehat{k}_g>0$, we construct
\begin{equation}
\begin{aligned}
    \mathbf{p}(r)
    &= \bigl[
        \sin(r\boldsymbol{\omega});
        \cos(r\boldsymbol{\omega})
    \bigr], \\
    \mathbf{s}_{g,r}
    &= \left[
        \mathbf{p}(r);
        \frac{r}{M};
        \frac{\log(1+\widehat{k}_g)}{\log(1+M)}
    \right], \\
    \mathbf{q}_{g,r}
    &= \operatorname{Embed}
    \left(\mathbf{c}_g,\mathbf{s}_{g,r}\right),
\end{aligned}
\label{eq:coordinate_queries}
\end{equation}
where $\mathbf{c}_g$ is the region center, $M$ is a fixed index scale, $\boldsymbol{\omega}$ contains logarithmically spaced frequencies from $2\pi/M$ to $\pi$, and semicolons denote concatenation. Sinusoidal features distinguish ranks, complemented by the monotonic index $r/M$. The logarithmic count term compresses the count range and conditions positions on local allocation without rescaling rank features. Thus, the count controls both query number and per-query cardinality information.

The coordinate decoder $D_\psi$ reads $\mathbf{Z}$ with these queries to predict offsets from region centers. We then obtain the corrected vertices by adding these offsets to the centers and collecting the predictions across candidate regions:
\begin{equation}
\begin{aligned}
    \Delta \hat{v}_{(g,r)}
    &= D_\psi\left(\mathbf{q}_{g,r},\mathbf{Z}\right) \\
    \widehat{\mathbf{v}}_{g,r}
    &= \mathbf{c}_g
    + \Delta \hat{v}_{(g,r)}, \\
    \widehat{\mathcal{V}}
    &= \bigcup_{g\in\mathcal{G}(\widetilde{\mathcal{V}})}
    \left\{
        \widehat{\mathbf{v}}_{g,r}
        \mid 0\leq r<\widehat{k}_g
    \right\}.
\end{aligned}
\label{eq:corrected_vertices}
\end{equation}

\noindent\textbf{Topology Reconstruction from Corrected Vertices.}
The corrected vertices specify geometry but not connectivity or face orientation. Following the vertex-to-face formulation of TaoFlowForge~\cite{fang2026taoflowforge}, we train $\mathcal{T}$ to reconstruct oriented mesh faces from a given vertex set.
At inference, we condition $\mathcal{T}$ solely on the refined vertices $\widehat{\mathcal{V}}$. Its latent flow model generates per-vertex topology representations, incorporating corrected coordinates through three-dimensional rotary positional encoding~\cite{su2024roformer}.

For each corrected vertex $i$, the topology decoder predicts edge features $\mathbf{f}_i$ and normals $\widehat{\mathbf{n}}_i$. Following TaoFlowForge, two distinct projections yield symmetric edge scores:
\begin{equation}
\begin{aligned}
    \mathbf{u}_i &= W_s\mathbf{f}_i,
    \qquad
    \mathbf{w}_i = W_d\mathbf{f}_i, \\
    a_{ij}
    &= \frac{
        \mathbf{u}_i^{\top}\mathbf{w}_j
        + \mathbf{u}_j^{\top}\mathbf{w}_i
    }{2}+b,
\end{aligned}
\label{eq:topology_edge_scores}
\end{equation}
where $W_s,W_d$ are learned projections and $b$ is a scalar bias. Averaging endpoint orderings ensures $a_{ij}=a_{ji}$ for undirected edges. With $p_{ij}=\sigma(a_{ij})$, we recover triangles whose three edge probabilities meet threshold $\tau$:
\begin{equation}
\begin{aligned}
    \mathcal{C}=\bigl\{(i,j,k)\mid{}&
    i<j<k,\\
    &\!\min(p_{ij},p_{ik},p_{jk})\geq\tau
    \bigr\}.
\end{aligned}
\label{eq:topology_triangle_recovery}
\end{equation}
These connections determine the triangles but leave their winding ambiguous.
To resolve triangle winding, let $\mathbf{g}_{ijk}$ be the geometric normal computed from corrected coordinates for $(i,j,k)\in\mathcal{C}$. We swap $j$ and $k$ when $\mathbf{g}_{ijk}^{\top}(\widehat{\mathbf{n}}_i+\widehat{\mathbf{n}}_j+\widehat{\mathbf{n}}_k)<0$, aligning the orientation with predicted vertex normals. These oriented triangles form $\widehat{\mathcal{F}}$, completing $\widehat{\mathcal{M}}$.

\subsection{Learning a Vertex Reconstruction Mapping via Vertex-level Autoencoding}
\label{sec:reference_reconstruction}

\noindent\textbf{Reference Correspondence and Query Construction.}
During reconstruction training, $\mathcal{V}^{*}$ serves as both input and target. To match this unordered set to predictions indexed by region and rank, we sort reference vertices within each region by the Morton codes of their quantized local coordinates. The resulting ranks $r=0,\ldots,k_g^{*}-1$ define targets $\mathbf{v}_{g,r}^{*}$ independently of input ordering.

To preserve this correspondence while learning allocation, we construct coordinate queries using the reference counts rather than the predicted counts. We use reference-count teacher forcing, constructing exactly $k_g^{*}$ coordinate queries per region:
\begin{equation}
    \mathbf{q}_{g,r}^{\mathrm{tr}}
    =
    \operatorname{Embed}
    \left(\mathbf{c}_g,\mathbf{s}(r,k_g^{*})\right),
    \quad 0\leq r<k_g^{*},
    \label{eq:reference_queries}
\end{equation}
where $\mathbf{s}(r,k_g^{*})$ is the slot encoding in Eq.~\eqref{eq:coordinate_queries} evaluated with the reference count. This pairs every query with a reference vertex, avoiding unmatched predictions from count errors. Coordinates are learned under reference allocation, while the count branch receives separate supervision.

\noindent\textbf{Coordinate Reconstruction.}
We supervise each prediction against its assigned reference vertex, normalizing residuals by the coarse-cell width $h$ to express errors at the local spatial scale. For an asset with $N$ valid reference vertices,
\begin{equation}
    \mathcal{L}_{\mathrm{pair}}
    =
    \frac{1}{3N}
    \sum_{g}\sum_{r=0}^{k_g^{*}-1}\sum_{a=1}^{3}
    \rho_{\beta}
    \left(
        \frac{
            \widehat{v}_{g,r,a}-v^{*}_{g,r,a}
        }{h}
    \right),
    \label{eq:paired_reconstruction}
\end{equation}
where $a$ indexes coordinate dimensions, $N=\sum_g k_g^{*}$, and $\rho_{\beta}$ is the Smooth-L1 penalty with threshold $\beta$. This objective ties each local query to its designated reference vertex, providing direct supervision for the coordinate mapping learned under the reference allocation.

A symmetric squared Chamfer term~\cite{fan2017pointset} complements the paired supervision by measuring geometric agreement independently of vertex ordering:
\begin{equation}
    \mathcal{L}_{\mathrm{coord}}
    =
    \mathcal{L}_{\mathrm{pair}}
    +
    \lambda_{\mathrm{CD}}
    \mathcal{L}_{\mathrm{CD}}
    \left(\widehat{\mathcal{V}},\mathcal{V}^{*}\right),
    \label{eq:coordinate_objective}
\end{equation}
where $\lambda_{\mathrm{CD}}$ weights the Chamfer term. Both losses exclude padding, and the Chamfer distance is evaluated on uniformly sampled subsets when the vertex sets are large.

\noindent\textbf{Local Vertex Allocation Supervision.}
Since coordinate training uses reference counts, the count branch needs explicit supervision to predict allocations at inference. Each valid candidate cell's reference count defines positive prefix slots and negative remaining slots:
\begin{equation}
    y_{g,r}
    =
    \mathbb{I}[r<k_g^{*}],
    \qquad r=0,\ldots,K-1.
    \label{eq:existence_targets}
\end{equation}
We supervise all $K$ slots, including those beyond the reference count. Since most cells occupy only a small fraction of these slots, directly averaging their binary losses would give disproportionate weight to negative labels. We therefore balance positive and negative supervision by first averaging each class within a cell and then across cells containing that class.

For each asset, let $\mathcal{S}_{g,c}=\{r:y_{g,r}=c\}$ be the slots of class $c\in\{0,1\}$ in cell $g$, and $\mathcal{G}_c$ the valid cells containing that class. The balanced loss is
\begin{equation}
\begin{aligned}
    \mathcal{L}_{c}
    &=
    \frac{1}{|\mathcal{G}_c|}
    \sum_{g\in\mathcal{G}_c}
    \frac{1}{|\mathcal{S}_{g,c}|}
    \sum_{r\in\mathcal{S}_{g,c}}
    \operatorname{BCE}(\ell_{g,r},c), \\
    \mathcal{L}_{\mathrm{BCE}}^{\mathrm{asset}}
    &=
    \frac{1}{|\mathcal{A}|}
    \sum_{c\in\mathcal{A}}\mathcal{L}_{c},
\end{aligned}
\label{eq:balanced_existence}
\end{equation}
where $\operatorname{BCE}$ operates on logits and $\mathcal{A}=\{c:|\mathcal{G}_c|>0\}$ includes only classes present in the asset, weighting them equally. Only padded cells are masked; valid cells with $k_g^{*}=0$ remain fully negative examples. Batch-averaging the asset losses gives $\mathcal{L}_{\mathrm{BCE}}$.

BCE supervises individual slots, whereas inference selects a complete prefix using Eq.~\eqref{eq:prefix_decode}. We therefore directly apply cross-entropy over prefix lengths:
\begin{equation}
    \mathcal{L}_{\mathrm{prefix}}
    =
    -\frac{1}{|\mathcal{G}_{B}|}
    \sum_{g\in\mathcal{G}_{B}}
    \log
    \frac{\exp s_g(k_g^{*})}
    {\sum_{k=0}^{K}\exp s_g(k)},
    \label{eq:prefix_supervision}
\end{equation}
where $\mathcal{G}_{B}$ contains all valid candidate cells in the batch. This term directly trains the quantity decision used to allocate coordinate queries, complementing the supervision of individual slot existence.  Combining slot-wise and prefix-level supervision define the vertex allocation objective:
\begin{equation}
    \mathcal{L}_{\mathrm{count}}
    =
    \mathcal{L}_{\mathrm{BCE}}
    +
    \lambda_{\mathrm{prefix}}
    \mathcal{L}_{\mathrm{prefix}}.
    \label{eq:allocation_objective}
\end{equation}

\noindent\textbf{Joint Reconstruction Objective.}
To make the shared latent representation support both local allocation and coordinate recovery, we combine their objectives:
\begin{equation}
    \mathcal{L}_{\mathrm{clean}}
    =
    \mathcal{L}_{\mathrm{coord}}
    +
    \lambda_{\mathrm{count}}
    \mathcal{L}_{\mathrm{count}}.
    \label{eq:joint_reconstruction}
\end{equation}
We jointly optimize $E_{\theta}$, $C_{\phi}$, and $D_{\psi}$, learning the reference reconstruction mapping used in encoder adaptation.
\subsection{Repurposing the Vertex-set Encoder via Reconstruction-Guided Training}
\label{sec:encoder_adaptation}

\noindent\textbf{Paired Training Data Construction.}
To adapt the reconstruction encoder to generation errors, we pair vertex sets generated by TaoFlowForge~\cite{fang2026taoflowforge} from reference images with the vertices of the corresponding reference meshes. These pairs capture vertex placement and local allocation errors arising from image-conditioned mesh generation, providing supervision for vertex-level correction.
We preserve the shared coordinate frame of each generated--reference pair and apply Eq.~\eqref{eq:fine_vertex_representation} to both sets, ensuring consistent coordinate and count comparisons. Generated vertices receive no additional synthetic perturbations. To respect decoder capacity, we discard an entire pair if either set exceeds $K$ unique fine-grid vertices in any coarse cell.

\noindent\textbf{Teacher-Guided Latent Alignment.}
Reference latents guide the encoding of imperfect inputs for count and coordinate decoding. We initialize the student $E_{\theta}$ from the reconstruction encoder and retain a frozen copy $E_{\theta_0}$ as teacher:
\begin{equation}
    \mathbf{Z}_{s}
    =
    E_{\theta}(\widetilde{\mathcal{V}}),
    \qquad
    \mathbf{Z}_{t}
    =
    E_{\theta_0}(\mathcal{V}^{*}),
    \label{eq:student_teacher_encoding}
\end{equation}
where $\theta_0$ denotes the encoder parameters learned during reference reconstruction and teacher features are detached. We align corresponding tokens with a cosine loss:
\begin{equation}
    \mathcal{L}_{\mathrm{latent}}
    =
    \frac{1}{L}
    \sum_{j=1}^{L}
    \left(
        1-
        \frac{
            \langle \mathbf{z}_{s,j},\mathbf{z}_{t,j}\rangle
        }{
            \|\mathbf{z}_{s,j}\|_2
            \|\mathbf{z}_{t,j}\|_2
        }
    \right),
    \label{eq:latent_alignment}
\end{equation}
where $\mathbf{z}_{s,j}$ and $\mathbf{z}_{t,j}$ are corresponding student and teacher tokens. This supervision encourages generated inputs to recover the latent representation of their reference configuration, which is shared by the count and coordinate decoders.

\noindent\textbf{Reconstruction Supervision through the Decoders.}
Cosine alignment constrains latent directions but not magnitudes. We therefore also supervise decoded counts and coordinates with $\mathcal{L}_{\mathrm{count}}$ and $\mathcal{L}_{\mathrm{coord}}$, tying adaptation to the target vertex configuration. Both decoders remain frozen to preserve the learned reconstruction mapping.

We apply the reconstruction objectives to each candidate cell in $\mathcal{G}(\widetilde{\mathcal{V}})$, using its reference count to supervise local allocation and construct coordinate queries through teacher forcing. These queries are paired with the corresponding reference vertices, while cells without reference vertices receive zero-count targets. Combining these reconstruction losses with teacher-guided latent alignment gives the adaptation objective
\begin{equation}
\begin{aligned}
    \mathcal{L}_{\mathrm{adapt}}
    ={}&
    \mathcal{L}_{\mathrm{coord}}
    +
    \lambda_{\mathrm{count}}(t)
    \mathcal{L}_{\mathrm{count}} \\
    &+
    \lambda_{\mathrm{latent}}
    \mathcal{L}_{\mathrm{latent}},
\end{aligned}
\label{eq:encoder_adaptation}
\end{equation}
where $t$ is the training step and $\lambda_{\mathrm{count}}(t)$ increases the count-loss weight during initial adaptation. Only the student encoder is updated, with reconstruction gradients propagated through both frozen decoders into its latent features.

\section{Experiments}
\label{sec:experiments}
\subsection{Datasets.}
\label{sec:datasets}
\begin{figure}[b]
    \centering
    \includegraphics[width=\columnwidth]{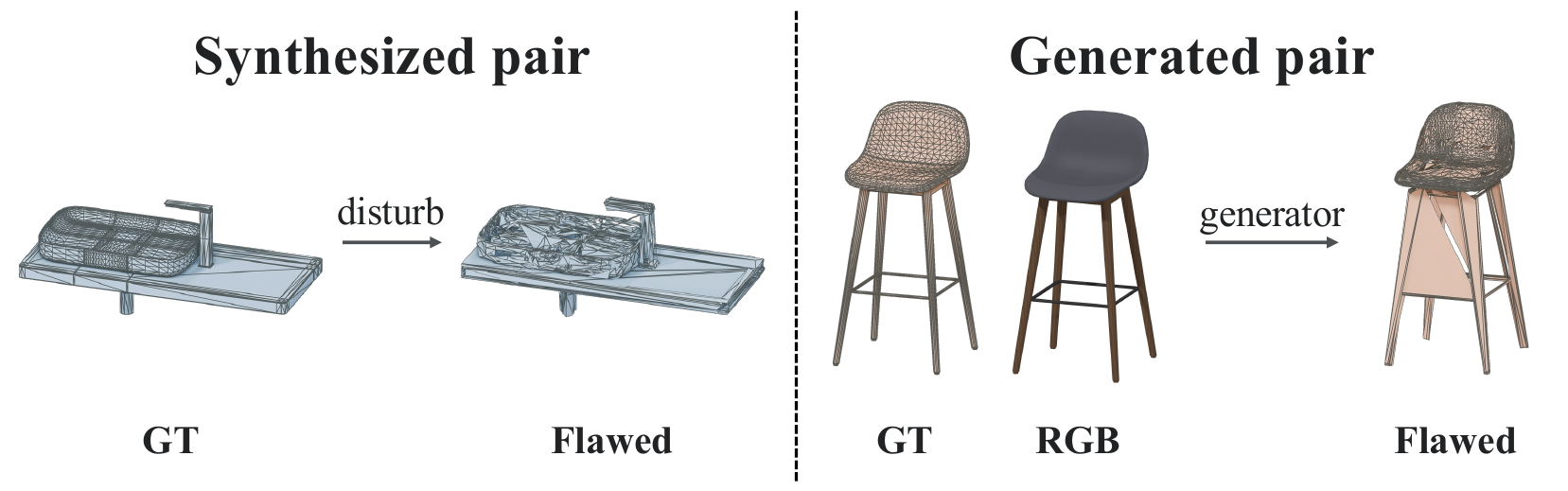}
    \caption{\textbf{Constructing training pairs for vertex correction.}
    Reference vertices are paired with their perturbed versions (left)
    or generator outputs (right) for supervision.}
    \label{fig:training_pairs}
\end{figure}
We use nearly 900k curated meshes from in-house collections and public datasets, including Objaverse~\cite{objaverse} and TexVerse~\cite{texverse}, for reconstruction training. Adaptation uses two types of training pairs, as illustrated in Fig.~\ref{fig:training_pairs}. Synthesized pairs are formed by disturbing reference vertices, with the GT vertices serving as targets.
We also construct nearly 400k generated--GT pairs using TaoFlowForge~\cite{fang2026taoflowforge}.
Our test sets contain 300 generated meshes each from TaoFlowForge and MeshFlow~\cite{li2026meshflow}. Their reference-asset sets are the same, and all test assets are excluded from training.
\begin{figure*}[t]
    \centering
    \includegraphics[width=\textwidth]{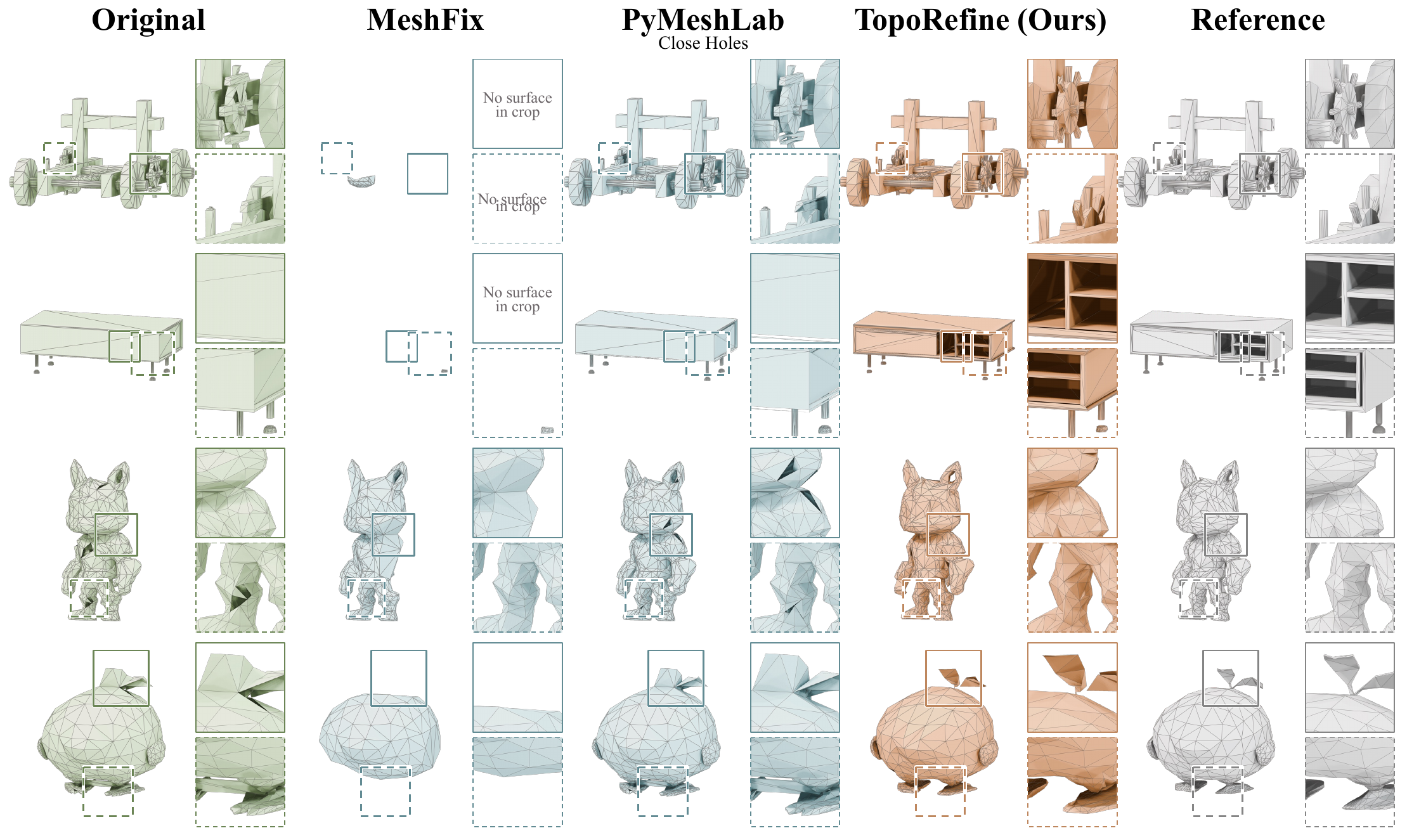}
    \caption{\textbf{Qualitative comparison of refinement methods on generated meshes.} Each row shows one asset. From left to right, the columns show the original input, MeshFix, PyMeshLab Close Holes, \shortname{}, and the reference mesh. Solid and dashed boxes link each full view to its two close-ups. ``No surface in crop'' marks a selected region containing no output surface.}
    \label{fig:mesh_refinement}
\end{figure*}
\begin{table*}[t]
    \centering
    \caption{
        \textbf{Quantitative comparison of refinement methods on generated meshes.}
        Results are macro-averaged over assets within each generator.
         Within each generator, the best scores are bold    and the second-best Euler error is underlined.
    }
    \label{tab:mesh_refinement}

    \small
    \setlength{\tabcolsep}{3pt}
    \renewcommand{\arraystretch}{1.12}

    \begin{tabular*}{\textwidth}{@{\extracolsep{\fill}}llccccc@{}}
        \toprule
        \multirow{1}{*}{Generator}
        & \multirow{1}{*}{Method}
        & CD-L1 ($\times 10^{2}$) $\downarrow$
        & HD ($\times 10$) $\downarrow$
        & ECD ($\times 10^{2}$) $\downarrow$
        & NC ($\times 10$) $\uparrow$
        & Euler Err. ($\times 10^{2}$) $\downarrow$ \\
    
        \midrule

        \multirow{4}{*}{\textbf{TaoFlowForge}}
        & Original (Unrefined)
        & 3.368 & 2.481 & 3.410 & 8.164 & 7.035 \\

        & MeshFix
        & 31.590 & 13.632 & 31.829 & 6.607
        & \textbf{0.860} \\

        & PyMeshLab Close Holes
        & 3.385 & 2.547 & 3.407 & 8.136 & 13.801 \\

        & \textbf{\shortname (Ours)}
        & \textbf{3.138}
        & \textbf{2.018}
        & \textbf{3.274}
        & \textbf{8.308}
        & \underline{4.974} \\

        \midrule

        \multirow{4}{*}{\textbf{MeshFlow}}
        & Original (Unrefined)
        & 2.025 & 1.772 & 2.261 & 8.462 & 1.259 \\

        & MeshFix
        & 22.042 & 10.949 & 22.132 & 7.326
        & \textbf{0.815} \\

        & PyMeshLab Close Holes
        & 2.054 & 1.834 & 2.269 & 8.435 & 1.420 \\

        & \textbf{\shortname (Ours)}
        & \textbf{1.946}
        & \textbf{1.759}
        & \textbf{2.153}
        & \textbf{8.469}
        & \underline{1.210} \\

        \bottomrule
    \end{tabular*}
\end{table*}

\subsection{Refinement of Generated Meshes}
\label{sec:mesh_refinement_results}
\noindent\textbf{Evaluation Metrics.}
We report Chamfer distance (CD-L1)~\cite{mescheder2019occupancy} and Hausdorff distance (HD)~\cite{huttenlocher1993comparing} to measure average and maximum surface deviation. Normal consistency (NC)~\cite{mescheder2019occupancy} measures normal agreement with the reference surface, while edge Chamfer distance (ECD)~\cite{wang2026nexus} evaluates geometric discrepancies between points sampled on mesh edges.
Euler error (Euler Err.) is the absolute Euler characteristic difference normalized by the reference face count, following the Open3D definition~\cite{zhou2018open3d}.
All metrics are computed per asset and macro-averaged within each generator.

\noindent\textbf{Quantitative Comparisons.}
Table~\ref{tab:mesh_refinement} shows that \shortname{} leads on all four geometric metrics for both generators, including MeshFlow, which is unseen during adaptation.
Relative to the unrefined inputs, HD decreases by 18.7\% on TaoFlowForge, while Euler error decreases by 29.3\% and 3.9\% on TaoFlowForge and MeshFlow, respectively.
MeshFix~\cite{attene2010meshfix} achieves the lowest Euler error but removes substantial surface regions and incurs large geometric errors.
\shortname{} improves geometric fidelity and Euler characteristic agreement relative to the inputs.
PyMeshLab Close Holes~\cite{pymeshlab} provides little geometric improvement.

\noindent\textbf{Qualitative Comparisons.}
Figure~\ref{fig:mesh_refinement} illustrates recovery of local structures. In the cabinet example, \shortname{} recovers the open compartments and internal shelves visible in the reference. For the bottom-row character, the top protrusions and contours around the feet more closely resemble the reference. Close Holes largely retains the original structural errors, while MeshFix removes substantial portions of the mechanical and cabinet examples. These local recoveries illustrate how vertex refinement helps connectivity reconstruction reproduce the reference mesh structure.

\subsection{Ablation Studies and Analysis}
\label{sec:ablation_analysis}
\noindent\textbf{Vertex Correction and Allocation.}
As shown in Table~\ref{tab:ablation_vertex_connectivity}, reconstructing connectivity alone leaves the measured errors almost unchanged, whereas correcting vertex positions reduces both surface and edge distances. This contrast suggests that geometric inaccuracies in the input vertices limit the improvements attainable through connectivity reconstruction alone. Adjusting vertex allocation further improves all three metrics, demonstrating that the number of vertices used to represent each region also matters. The results therefore support correcting both vertex placement and allocation before reconstructing connectivity.

\begin{table}[t]
    \centering
    \caption{\textbf{Ablation of vertex correction and allocation.}
    \emph{Original} is unrefined; \emph{Topology only} reconstructs faces from unrefined vertices.
    \emph{Fixed input counts} refines vertex positions only, while \shortname also adjusts local vertex counts.
    All three reconstruction variants share the same topology model $\mathcal{T}$ and weights.}
    \label{tab:ablation_vertex_connectivity}
    \small
    \setlength{\tabcolsep}{3pt}
    \renewcommand{\arraystretch}{1.1}
    \begin{tabular*}{\columnwidth}{@{\extracolsep{\fill}}lccc@{}}
    \toprule
    Variant & CD-L1($\times 10^{2}$) $\downarrow$ & HD($\times 10$) $\downarrow$ & ECD($\times 10^{2}$) $\downarrow$ \\
    \midrule
    Original                  & 3.368          & 2.481          & 3.410 \\
    Topology only             & 3.368          & 2.480          & 3.410 \\
    Fixed input counts        & 3.287          & 2.265          & 3.336 \\
    \textbf{\shortname (Ours)} & \textbf{3.138} & \textbf{2.018} & \textbf{3.274} \\
    \bottomrule
\end{tabular*}
\vspace{-10pt}
\end{table}

\noindent\textbf{Reconstruction-Guided Adaptation.}
We first investigate whether adaptation benefits from combining synthesized corruptions with generator-produced errors. Starting from the same synthetically adapted checkpoint, we continue training with either source alone or an equal mixture, keeping both reconstruction decoders frozen. As shown in Table~\ref{tab:ablation_adaptation}, using generated examples alone weakens recovery on synthesized inputs without improving performance on TaoFlowForge outputs over synthesized-only continuation. Mixing the two sources improves recovery in both settings, suggesting that synthesized supervision remains useful when adapting the model to errors in generated vertices.

\begin{figure}[t]
    \centering
    \includegraphics[width=\linewidth]{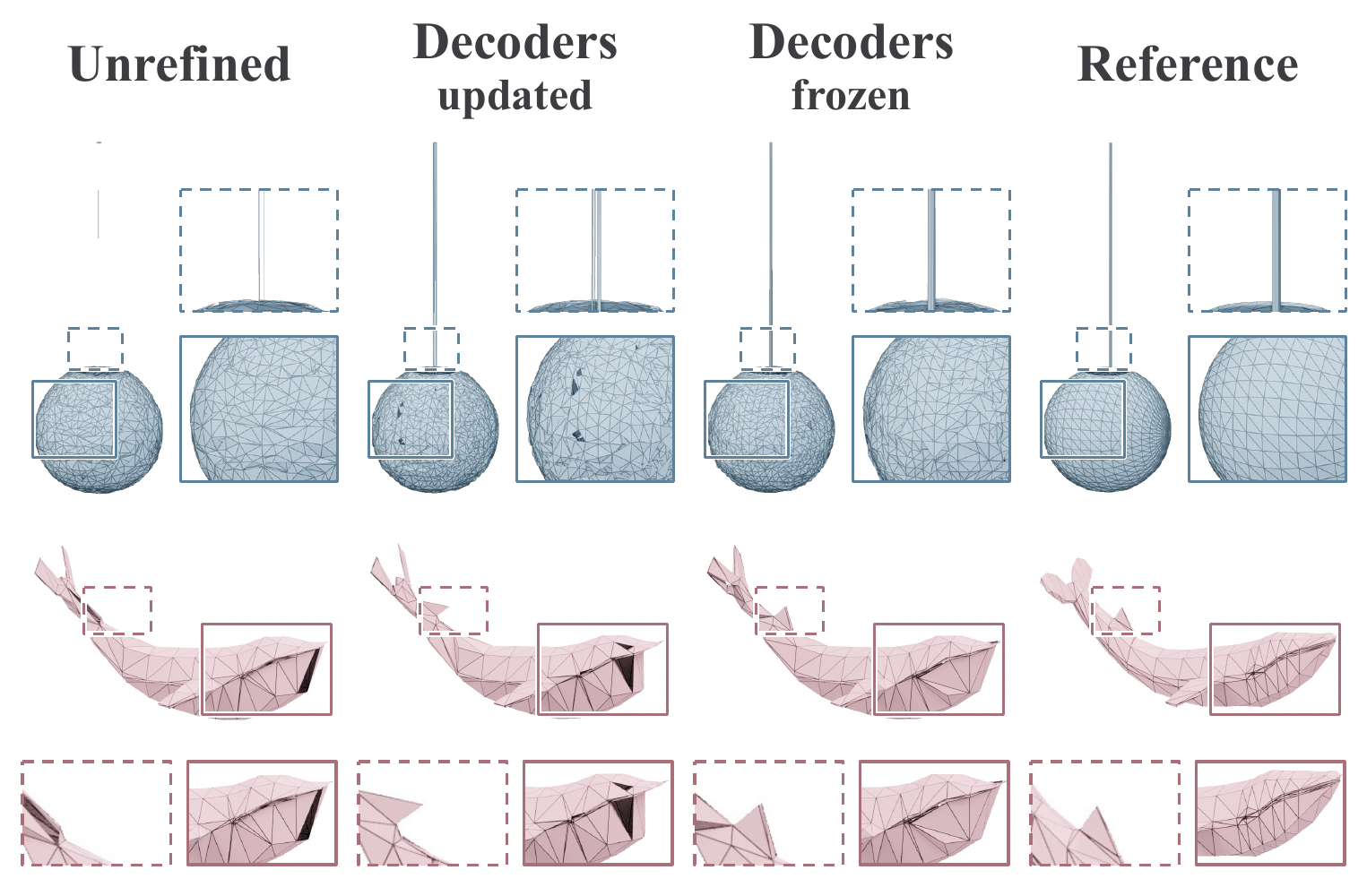}
    \caption{\textbf{Recovering continuous surfaces and thin structures with frozen decoders.} Updating or freezing both reconstruction decoders under mixed-data training produces different local surface structures. Close-ups highlight surface continuity and thin structures, alongside the unrefined and reference meshes.}
    \label{fig:adaptation_qualitative}
\end{figure}

We further examine whether this adaptation should modify the reconstruction mapping learned from clean vertices by comparing encoder-only adaptation with joint encoder--decoder updates under the same mixed-data setting. Freezing the decoders gives better recovery on generated inputs while maintaining comparable performance on synthesized corruptions. In Figure~\ref{fig:adaptation_qualitative}, joint updates leave local surface gaps in the spherical and fish examples, whereas the frozen-decoder variant reconstructs more continuous surfaces and recovers the thin vertical structure more completely. This comparison supports retaining the pretrained reconstruction mapping and adapting the encoder to produce latent features that the existing decoders can reconstruct reliably.
\begin{table}[t]
    \centering
    \caption{\textbf{Vertex recovery across adaptation data sources and decoder update settings.}
    All runs start from the same model after initial adaptation to
    synthesized corruptions. Mixed uses equal proportions of synthesized
    and TaoFlowForge examples. The decoder setting applies to both
    reconstruction decoders.}
    \label{tab:ablation_adaptation}

    \small
    \setlength{\tabcolsep}{3pt}
    \renewcommand{\arraystretch}{1.08}
    \begin{tabular*}{\columnwidth}{@{\extracolsep{\fill}}llcc@{}}
        \toprule
        \multicolumn{2}{c}{Adaptation setting} &
        \multicolumn{2}{c}{Test vertex F1 (\%) $\uparrow$} \\
        \cmidrule(r){1-2}\cmidrule(l){3-4}
        Data & Decoders & Synthesized & TaoFlowForge \\
        \midrule
        Synthesized    & Frozen  & 90.4 & 28.5 \\
        TaoFlowForge & Frozen  & 72.0 & 27.4 \\
        \midrule
        Mixed          & Updated               & \textbf{91.7} & 28.9 \\
        \textbf{Mixed} & \textbf{Frozen} (Ours) & 91.6 & \textbf{29.4} \\
        \bottomrule
    \end{tabular*}
\end{table}

\section{Conclusion}
\label{sec:conclusion}
We presented \shortname, a geometry-guided mesh refinement framework that corrects vertex positions and adjusts local vertex allocation before reconstructing connectivity. This formulation addresses geometric errors in the vertex set that connectivity changes alone may leave unresolved. Through a shared latent shape representation, \shortname couples vertex allocation with coordinate reconstruction, allowing local corrections to draw on the overall shape. Extensive experiments show improvements in geometric accuracy and connectivity quality across different generators, with robust generalization to in-the-wild generation outputs.

{
    \small
    \bibliographystyle{references}
    \bibliography{main}
}

\clearpage
\maketitlesupplementary
\appendix

\begin{figure*}[!hb]
    \centering
    \includegraphics[width=\textwidth]{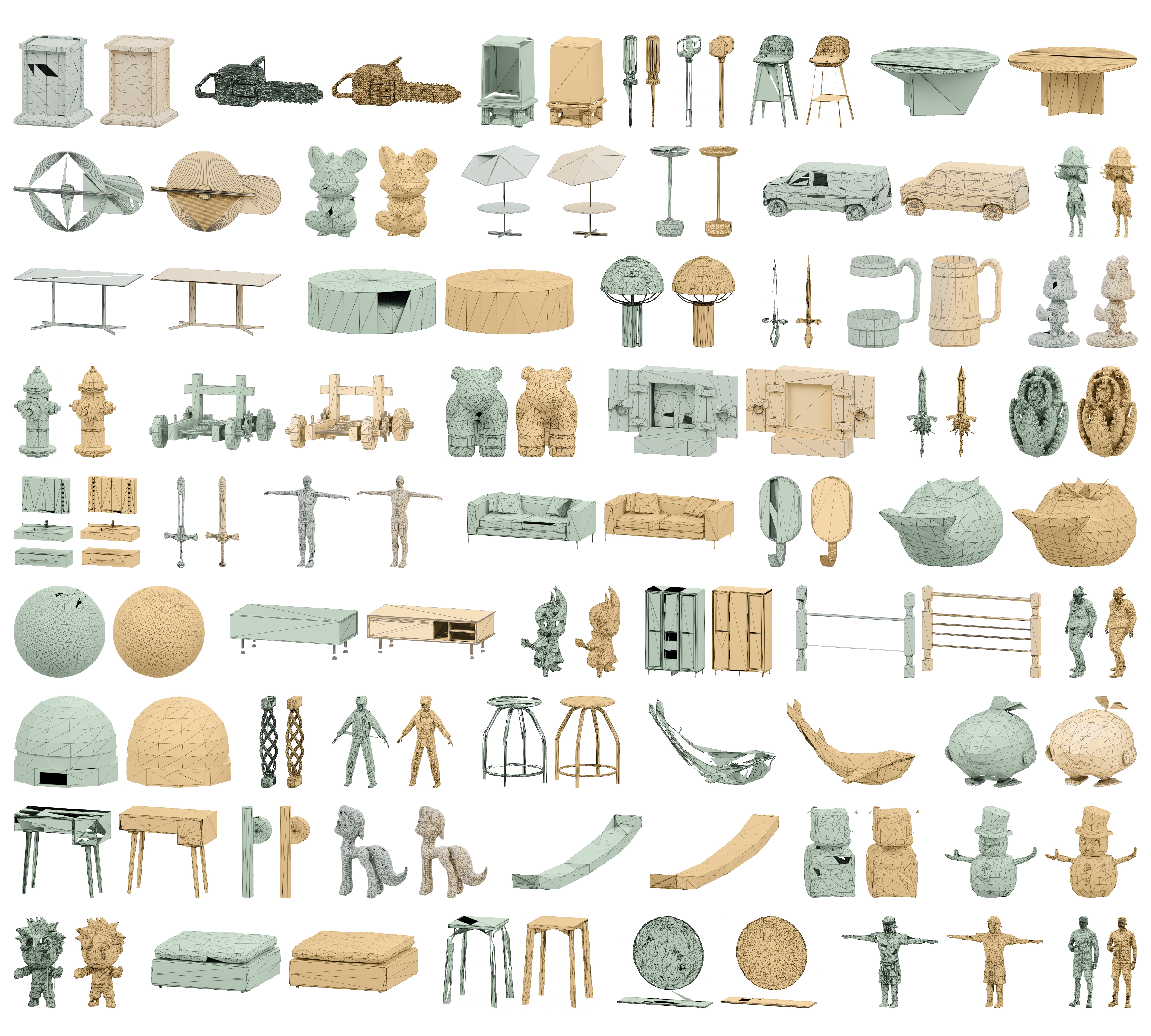}
    \caption{\textbf{Gallery of \shortname{} results.} Each pair shows the input mesh (left, green) and the refined mesh (right, gold). The examples illustrate the recovery of missing surfaces and the correction of spurious connections across diverse shapes and mesh resolutions. \textit{Best viewed with zoom-in.}}
    \label{fig:supp_gallery}
\end{figure*}

\section*{Overview}

\noindent\textbf{\ref{sec:topoRefine_gallery}. \shortname{} Gallery.}

\noindent\textbf{\ref{sec:more_comparison}. Additional Qualitative Comparisons.}
Additional results on commercial model, TaoFlowForge, and MeshFlow.

\noindent\textbf{\ref{sec:additional_quantitative}. Additional Quantitative Results.}
Additional quantitative evaluation on TaoFlowForge and MeshFlow outputs.

\noindent\textbf{\ref{sec:more_ablation_results}. Decoder Adaptation Ablation.}

\noindent\textbf{\ref{sec:implementation_details}. Implementation Details.}

\noindent\textbf{\ref{sec:supp_limitations}. Limitations.}

\section{TopoRefine Gallery}
\label{sec:topoRefine_gallery}

Figure~\ref{fig:supp_gallery} shows results across shapes and resolutions.
\clearpage

\begin{figure*}[!t]
    \centering
    \includegraphics[
    width=\textwidth,
    height=\textheight,
    keepaspectratio
]{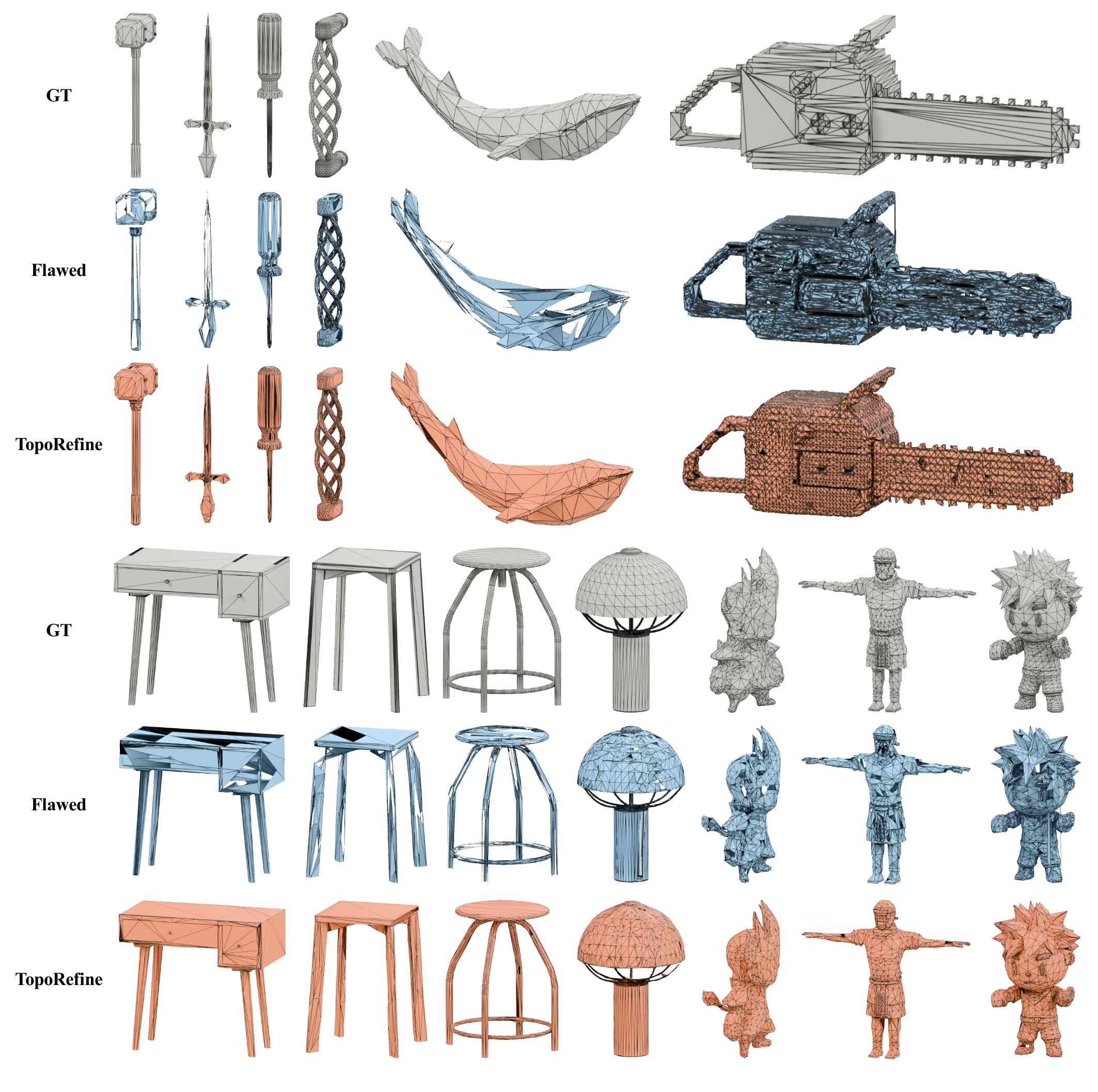}
    \caption{\textbf{\textbf{Qualitative results on outputs from a commercial 3D generation model.}}
    Within each group, the rows show the reference meshes (GT), meshes generated, retopologized, and simplified by the same commercial system (Flawed), and \shortname{} results, from top to bottom.}
    \label{fig:supp_meshy}
\end{figure*}

\section{Additional Qualitative Comparisons}
\label{sec:more_comparison}
\noindent\textbf{Commercial Model Outputs.}
Figure~\ref{fig:supp_meshy} shows refinement results on meshes generated by a commercial 3D generation model.
The same commercial system performs retopology and simplification using its built-in functions, with target face counts set to those of the corresponding reference meshes.
\shortname{} restores missing surfaces in the hammer head, whale body, and furniture panels while improving the continuity of thin handles and legs.
These results show that \shortname{} can serve as a learning-based refinement step in commercial 3D generation workflows, directly post-processing these outputs to repair surface gaps and broken thin structures.

\begin{figure*}[!t]
    \centering
    \includegraphics[width=\textwidth]{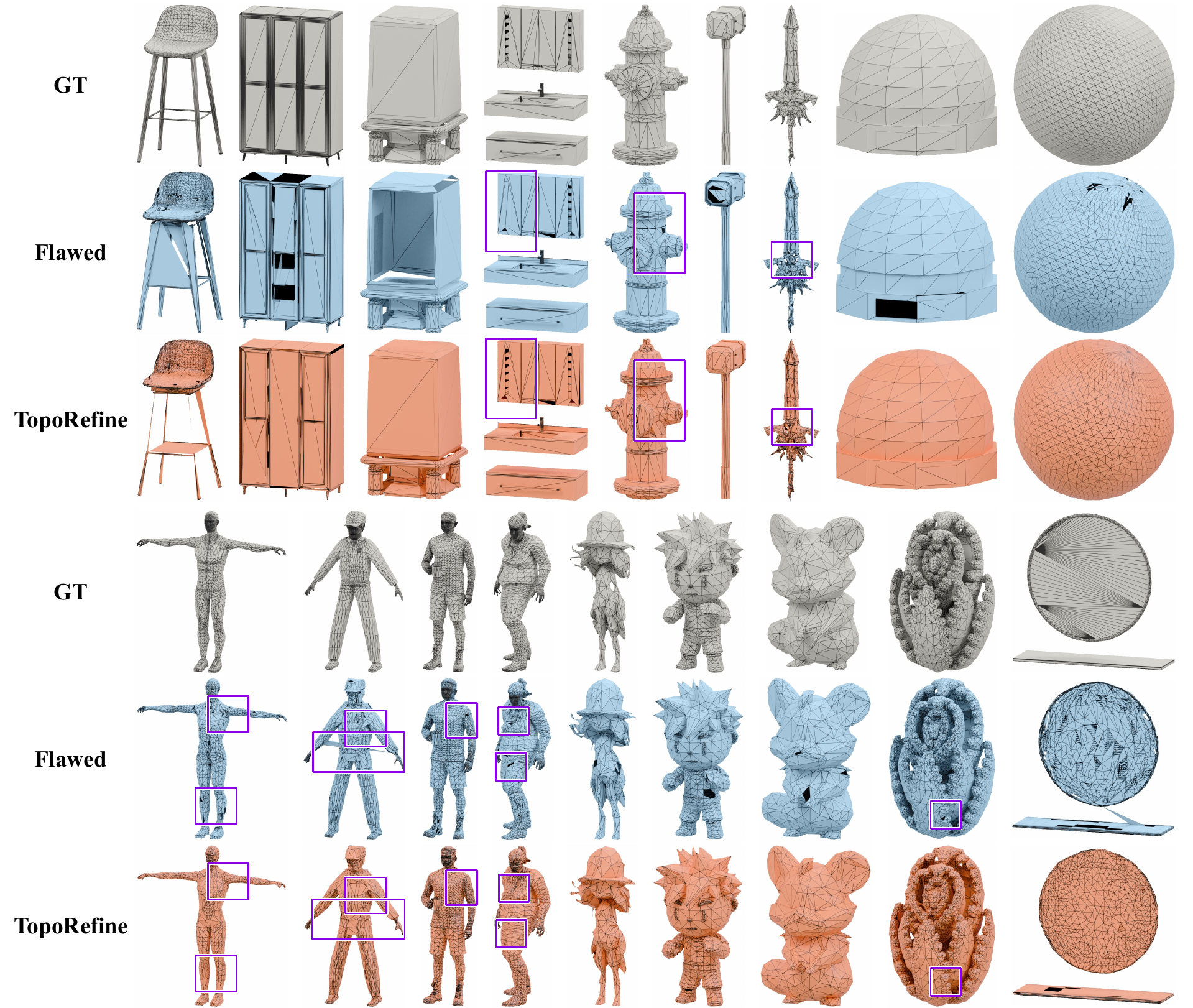}
    \caption{\textbf{Additional qualitative comparisons on TaoFlowForge outputs.} Within each group, the rows show the reference meshes (GT), unrefined TaoFlowForge outputs (Flawed), and \shortname{} results, from top to bottom. In the wardrobe, refinement closes two gaps in the central panel while preserving the door seams. For the figure in the cap, it removes faces connecting the forearms to the torso, restoring the open spaces visible in the reference.}
    \label{fig:supp_taoflowforge}
\end{figure*}

\noindent\textbf{TaoFlowForge Outputs.}
Figure~\ref{fig:supp_taoflowforge} shows additional refinement results on outputs from TaoFlowForge.
The inputs generally preserve the overall object structure but contain local gaps and incorrect connections between
parts.
In the wardrobe, \shortname{} closes the gaps in the central panel while preserving the door seams.
For the figure in the cap, it removes faces connecting the forearms to the torso.
Surface recovery is also visible in the dome and sphere, where refinement closes gaps in otherwise continuous surfaces.
These examples illustrate how vertex refinement helps connectivity reconstruction recover missing surfaces while retaining the intended openings between components.

\begin{figure*}[!t]
    \centering
    \includegraphics[width=\textwidth]{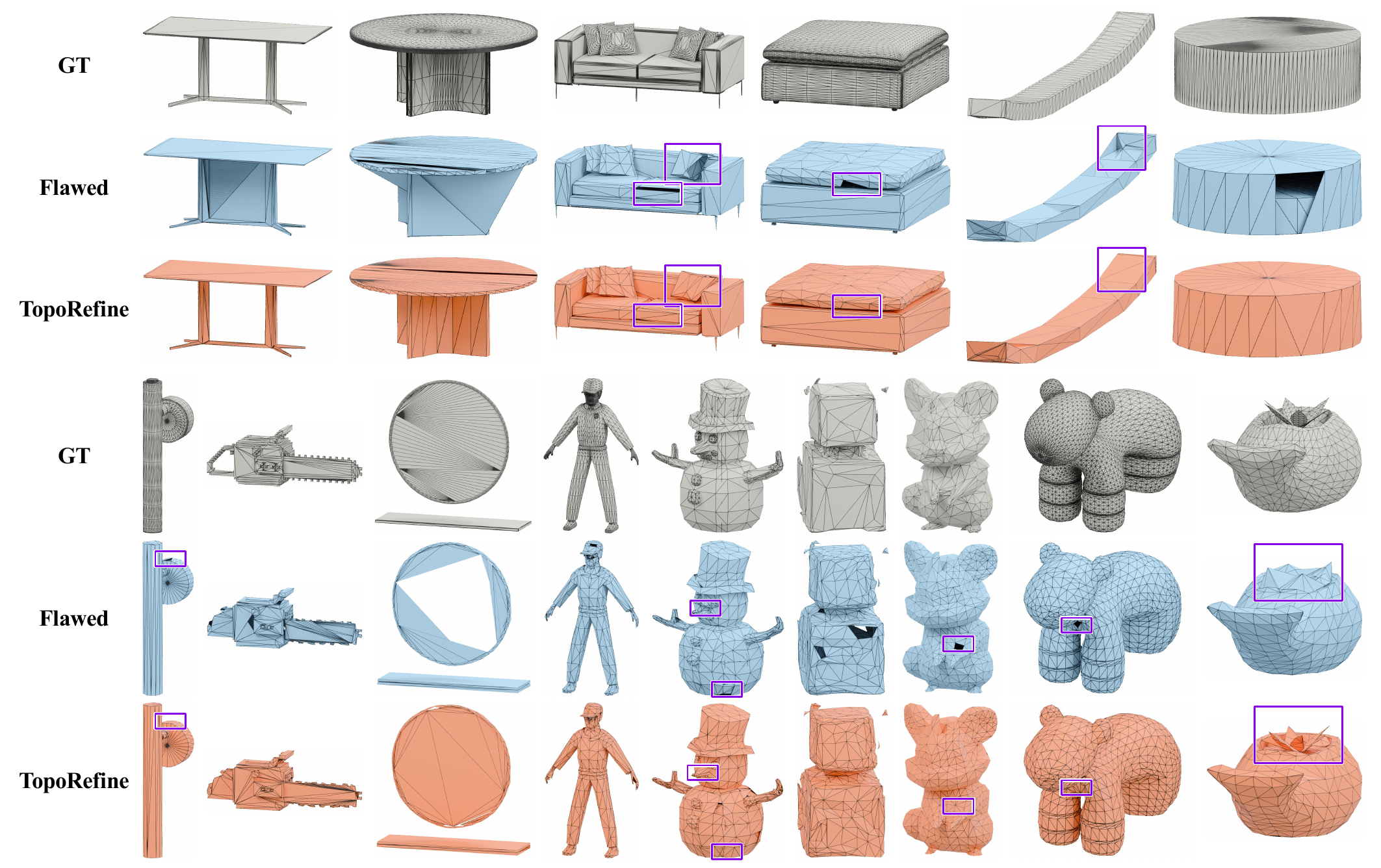}
    \caption{\textbf{Additional qualitative comparisons on MeshFlow outputs.} Within each group, the rows show the reference meshes (GT), unrefined MeshFlow outputs (Flawed), and \shortname{} results, from top to bottom. In the rectangular table, refinement removes the faces spanning the space between the two supports. It also closes gaps in the sofa and ottoman and restores the missing surface of the round mirror. Purple boxes highlight local corrections.}
    \label{fig:supp_meshflow}
\end{figure*}

\noindent\textbf{MeshFlow Outputs.}
Figure~\ref{fig:supp_meshflow} shows additional refinement results on outputs from MeshFlow, a generator unseen during training.
The outputs contain both missing surface regions and incorrect connections.
In the rectangular table, \shortname{} removes faces spanning the space between the two supports, restoring their separation.
It also closes gaps in the sofa and ottoman and recovers the missing surface of the round mirror.
These examples involve both adding missing surfaces and removing faces that connect separate parts.
These results show that the learned refinement can also correct local defects in outputs from a generator unseen during training.

\section{Additional Quantitative Results}
\label{sec:additional_quantitative}

\begin{table*}[t]
    \centering
    \caption{\textbf{Reference-connectivity recovery and mesh-size agreement.} T-F1 measures reference-connectivity agreement at thresholds $0.005D$ and $0.01D$, where $D$ is the reference bounding-box diagonal. $e_V$ and $e_F$ measure vertex- and face-count errors using natural logarithms. NME is reported as an auxiliary diagnostic. \shortname does not explicitly enforce manifoldness or watertightness. T-F1 and NME are reported in percent. Best mean T-F1 and count-error scores within each generator are bold.}
    \label{tab:supp_topology_counts}

    \small
    \setlength{\tabcolsep}{4pt}
    \renewcommand{\arraystretch}{1.08}

    \begin{tabular*}{\textwidth}{@{\extracolsep{\fill}}llccccc@{}}
        \toprule
        \multirow{2}{*}{Generator} & \multirow{2}{*}{Method} & \multicolumn{2}{c}{Reference Connectivity} & \multicolumn{2}{c}{Mesh Size} & Auxiliary \\
        \cmidrule(lr){3-4}
        \cmidrule(lr){5-6}
        \cmidrule(lr){7-7}
        & & T-F1$_{0.005}$ $\uparrow$ & T-F1$_{0.01}$ $\uparrow$ & $e_V$ $\downarrow$ & $e_F$ $\downarrow$ & NME \\
        \midrule

        TaoFlowForge & Original & 8.976 & 18.949 & 0.575 & 0.602 & 14.940 \\
        & MeshFix & 3.052 & 6.023 & 2.798 & 2.824 & 0.000 \\
        & PyMeshLab Close Holes & 8.779 & 18.595 & 0.571 & 0.567 & 0.400 \\
        & \textbf{\shortname} & \textbf{9.405} & \textbf{19.185} & \textbf{0.488} & \textbf{0.498} & 14.410 \\

        \midrule

        MeshFlow & Original & 0.694 & 5.622 & 1.812 & 1.788 & 11.220 \\
        & MeshFix & 0.234 & 2.309 & 3.385 & 3.458 & 0.000 \\
        & PyMeshLab Close Holes & 0.659 & 5.437 & 1.818 & 1.839 & 0.350 \\
        & \textbf{\shortname} & \textbf{0.754} & \textbf{5.700} & \textbf{1.780} & \textbf{1.749} & 12.070 \\

        \bottomrule
    \end{tabular*}
\end{table*}

\begin{figure*}[!b]
    \centering
    \includegraphics[width=\textwidth]{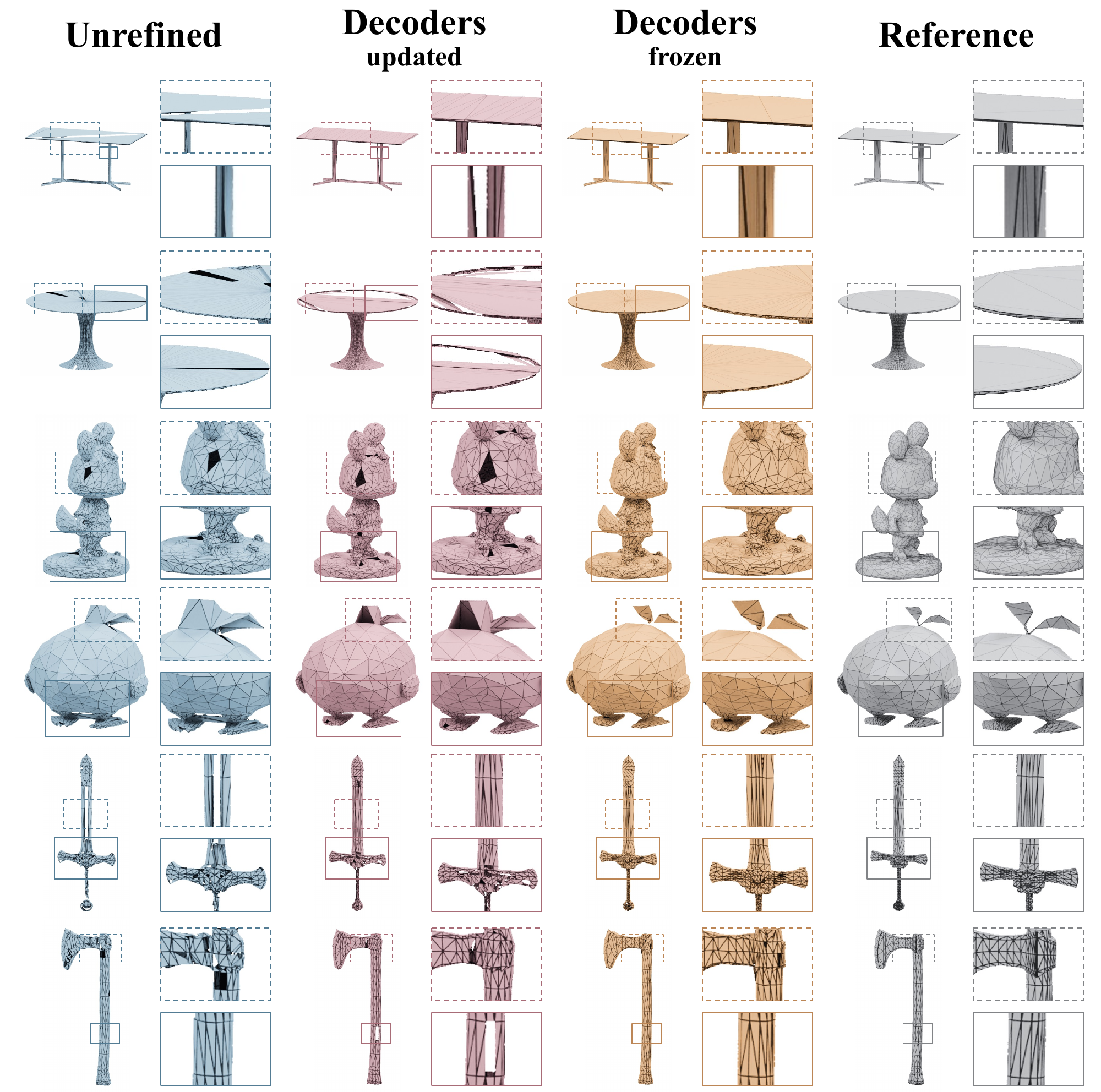}
    \caption{\textbf{Additional qualitative results for decoder adaptation.} From left to right: unrefined input, joint encoder--decoder updates, encoder-only adaptation with both decoders frozen, and reference mesh. Dashed and solid boxes link each full view to its upper and lower close-ups, respectively. Joint updates leave gaps in the round tabletop and axe handle. Freezing both reconstruction decoders improves continuity in these regions and gives results closer to the reference.}
    \label{fig:supp_decoder_ablation}
\end{figure*}
We complement the main evaluation with reference-connectivity recovery, edge manifoldness, and mesh-size agreement on TaoFlowForge~\cite{fang2026taoflowforge} and MeshFlow~\cite{li2026meshflow}. We average per-asset metrics for each generator.

\noindent\textbf{Topology Recovery.}
We measure agreement with reference connectivity using edge-topology F1 (T-F1). In each direction, we independently match each vertex to its nearest counterpart within the distance threshold. An edge matches if its endpoints map to distinct vertices joined by an edge in the other mesh. T-F1 is the harmonic mean of the two directional match fractions. As an auxiliary diagnostic, we report NME, the percentage of unique undirected edges incident to more than two faces. \shortname targets recovery of the reference vertices and connectivity without explicitly enforcing manifoldness or watertightness.
As shown in Table~\ref{tab:supp_topology_counts}, \shortname achieves the highest mean T-F1 at both thresholds on both generators. MeshFix and PyMeshLab Close Holes attain lower NME but lower T-F1. This comparison highlights the distinction between reducing non-manifold edges and recovering reference connectivity.

\noindent\textbf{Vertex Count and Mesh Size.}
We measure errors in vertex and face counts to evaluate agreement with the reference.
\begin{equation}
    e_V=\left|\log\frac{V}{V^*}\right|,
    \qquad
    e_F=\left|\log\frac{F}{F^*}\right|,
\end{equation}
where starred quantities refer to the reference mesh and $V$ counts vertices used by faces. Both metrics measure global count agreement.
In Table~\ref{tab:supp_topology_counts}, \shortname has the lowest mean count errors on both generators. On TaoFlowForge, $e_V$ drops from $0.575$ to $0.488$ and $e_F$ from $0.602$ to $0.498$. Both improve on a majority of assets. The gains on MeshFlow are smaller: $e_V$ drops from $1.812$ to $1.780$ and $e_F$ from $1.788$ to $1.749$.
\begin{table*}[!b]
    \centering
    \caption{\textbf{Evaluation on LATO.2 outputs.} We use the same metric definitions as in the preceding comparisons. CD-L1, ECD, and Euler Err. are scaled by $10^2$, and HD and NC by $10$. T-F1 and NME are reported in percent. NME serves as an auxiliary diagnostic.}
    \label{tab:supp_lato2_limitations}

    \small
    \setlength{\tabcolsep}{4pt}
    \renewcommand{\arraystretch}{1.08}

    \begin{tabular*}{\textwidth}{@{\extracolsep{\fill}}p{0.26\textwidth}cccc@{}}
        \toprule
        \multirow{2}{*}{Method} & \multicolumn{4}{c}{Geometry} \\
        \cmidrule(lr){2-5}
        & CD-L1 ($\times 10^2$) $\downarrow$ & HD ($\times 10$) $\downarrow$ & ECD ($\times 10^2$) $\downarrow$ & NC ($\times 10$) $\uparrow$ \\
        \midrule
        Original & 20.910 & 6.231 & 21.663 & 5.542 \\
        MeshFix & 42.907 & 14.476 & 44.486 & 5.057 \\
        PyMeshLab Close Holes & 20.996 & 6.240 & 21.708 & 5.550 \\
        \shortname & 20.792 & 6.180 & 21.731 & 5.618 \\
        \bottomrule
    \end{tabular*}

    \par\medskip

    \begin{tabular*}{\textwidth}{@{\extracolsep{\fill}}p{0.26\textwidth}cccccc@{}}
        \toprule
        \multirow{2}{*}{Method} & \multicolumn{3}{c}{Reference Topology} & \multicolumn{2}{c}{Mesh Size} & Auxiliary \\
        \cmidrule(lr){2-4}
        \cmidrule(lr){5-6}
        \cmidrule(lr){7-7}
        & T-F1$_{0.005}$ $\uparrow$ & T-F1$_{0.01}$ $\uparrow$ & Euler Err. ($\times 10^2$) $\downarrow$ & $e_V$ $\downarrow$ & $e_F$ $\downarrow$ & NME \\
        \midrule
        Original & 0.023 & 0.164 & 80.435 & 0.757 & 0.899 & 47.260 \\
        MeshFix & 0.000 & 0.001 & 0.879 & 6.072 & 7.056 & 0.000 \\
        PyMeshLab Close Holes & 0.017 & 0.120 & 18.914 & 0.766 & 0.813 & 1.090 \\
        \shortname & 0.023 & 0.181 & 7.265 & 0.789 & 0.979 & 14.850 \\
        \bottomrule
    \end{tabular*}
\end{table*}

\section{Decoder Adaptation Ablation}
\label{sec:more_ablation_results}

Figure~\ref{fig:supp_decoder_ablation} compares joint encoder--decoder updates with encoder-only adaptation using the same mixture of synthesized and TaoFlowForge examples. The examples support retaining the pretrained reconstruction mapping while adapting to flawed inputs.

\section{Implementation Details}
\label{sec:implementation_details}
\noindent\textbf{Architecture.} We use fine and coarse grids of resolutions $512^3$ and $64^3$, respectively, with a maximum local allocation of $K=128$ vertices. The encoder produces 1,024 latent tokens with 960 channels. The allocation decoder uses four cross-attention blocks with 1,024 channels and 16 heads, while the coordinate decoder uses nine blocks with 960 channels and 15 heads.

\noindent\textbf{Training schedule.} For vertex reconstruction, we initialize from pretrained reconstruction weights and use AdamW with weight decay 0.01 and a cosine learning-rate schedule. Reconstruction learning rates are $10^{-5}$ for the encoder and coordinate decoder and $10^{-4}$ for the allocation decoder. Encoder adaptation uses a base learning rate of $10^{-4}$, first on synthetically corrupted meshes and then on an equal mixture of synthesized and TaoFlowForge-generated examples, with both decoders frozen. All training uses BF16 mixed precision. Synthesized adaptation uses 64 examples per GPU, a 300-update warmup, cosine decay to one tenth of the base rate, and gradient clipping at a norm of 1.0.

\noindent\textbf{Synthesized corruptions.} Synthesized corruption combines Gaussian position perturbations constrained to the original coarse cells with local vertex addition or removal. Proposal scales follow a curriculum over $\{0,0.1,0.25,0.5,1.0\}$ in coarse-cell widths. We retain clean inputs with probability 0.15; otherwise, each occupied cell undergoes count corruption with probability 0.3.
We sample addition and removal with equal probability and request changes of 20\%--50\% of the local vertex count, subject to feasibility, while preserving occupied coarse cells.

\noindent\textbf{Adaptation objective.} For synthesized adaptation, we set the Smooth-L1 threshold to $\beta=0.05$ in coarse-cell units and $\lambda_{\mathrm{CD}}=0.1$, computing Chamfer loss on at most 4,096 vertices per set. We use $\lambda_{\mathrm{prefix}}=0.15$ and $\lambda_{\mathrm{latent}}=1.0$, and linearly increase the count-loss weight to 0.1 over the first 500 updates.

\noindent\textbf{Vertex-to-face training.} Following the vertex-to-face training procedure of TaoFlowForge~\cite{fang2026taoflowforge}, we train the topology model $\mathcal{T}$ on the same set of nearly 900k reference meshes used for vertex reconstruction.

\section{Limitations}
\label{sec:supp_limitations}

\noindent\textbf{Dependence on Input Quality.}
\shortname works best when the generated mesh preserves the target's overall structure. Our model corrects vertex positions and adjusts local counts using candidate coarse cells determined by the input vertices. It does not explicitly propose new coarse cells to reconstruct entirely missing components. When the input contains severe structural distortions or lacks major components, local vertex refinement has limited ability to recover the target shape.

\begin{figure}[!h]
    \centering
    \includegraphics[width=\columnwidth]{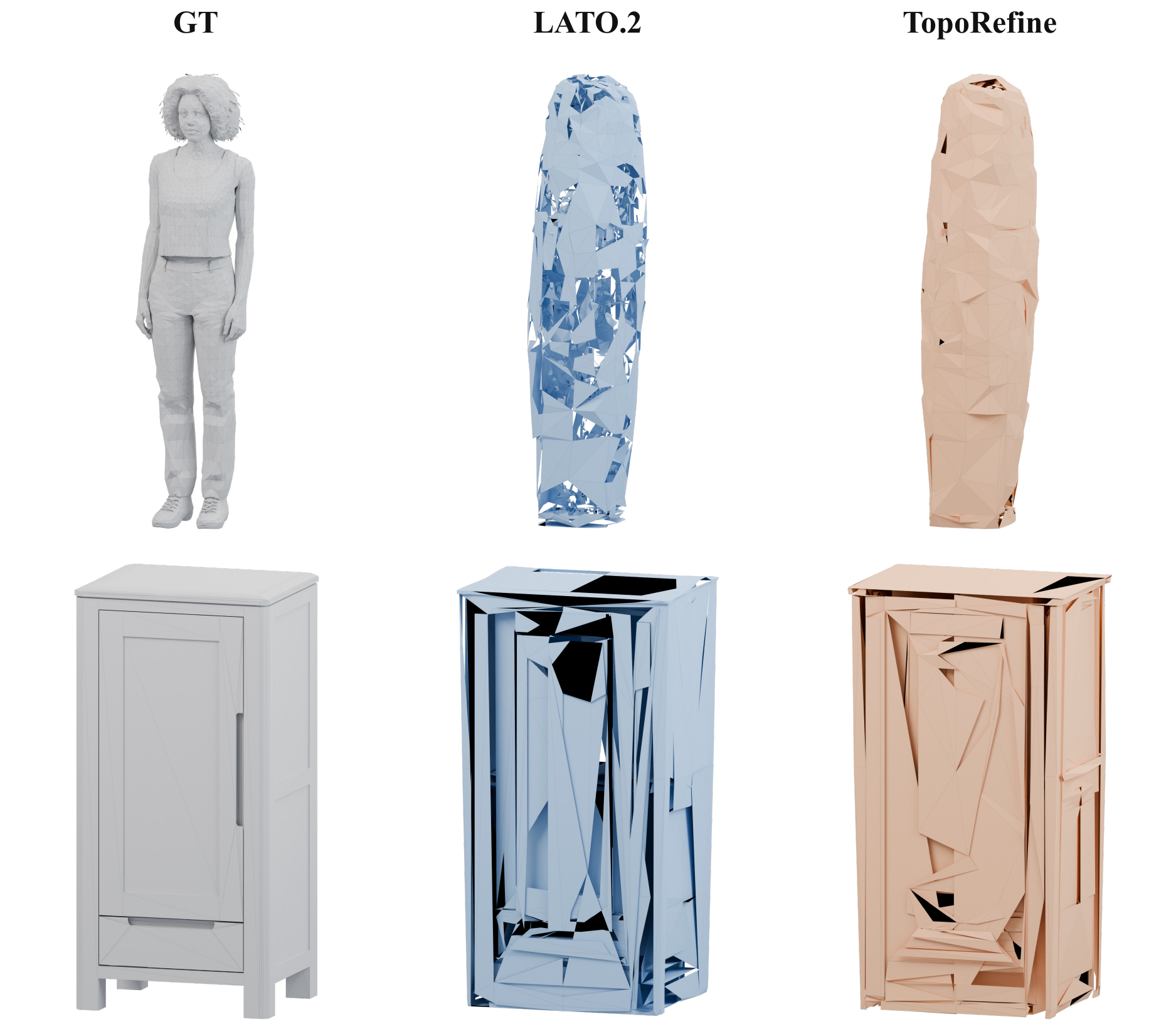}
    \caption{\textbf{Limitations on LATO.2 outputs.} From left to right: reference mesh, LATO.2 output, and \shortname{} result. Most LATO.2 outputs in our evaluation deviate substantially from their reference meshes. In such cases, refinement can reconnect fragmented surface regions, but the overall shape remains close to that of the input rather than the reference. The person's silhouette remains distorted, and the cabinet panel is still missing.}
    \label{fig:supp_lato2_limitations}
\end{figure}

\noindent\textbf{Evaluation on LATO.2 Outputs.}
We examine this limitation on outputs from LATO.2~\cite{lato2}.
Figure~\ref{fig:supp_lato2_limitations} shows two representative examples, and Table~\ref{tab:supp_lato2_limitations} summarizes the results across the evaluation set. In both examples, \shortname reconnects fragmented surface regions along the overall shape of the input mesh. However, the person's silhouette remains distorted, and the cabinet's missing panel is not recovered. Quantitatively, \shortname reduces Euler error and the percentage of non-manifold edges, but the refined meshes still exhibit large geometric errors and low T-F1 scores. These results indicate that improving local surface continuity is insufficient to ensure recovery of the reference shape when the input contains severe structural distortions or lacks major components.

\end{document}